\documentclass[aps,pra,longbibliography,reprint,amsmath,amssymb,
superscriptaddress,floatfix]{revtex4-2}

\usepackage{graphicx}
\usepackage{dcolumn}
\usepackage{bm}
\usepackage{color}
\usepackage{physics}
\usepackage{hyperref}
\usepackage{subfigure}
\hypersetup{
    colorlinks = true,
    linkcolor = blue,
    citecolor = blue,
    anchorcolor = blue,
    urlcolor = blue
}

\def\lesssim{\ \raise.3ex\hbox{$<$}\kern-0.8em\lower.7ex\hbox{$\sim$}\ }
\def\gesim{\ \raise.3ex\hbox{$>$}\kern-0.8em\lower.7ex\hbox{$\sim$}\ }

\newcommand \beq{\begin{eqnarray}}
\newcommand \eeq{\end{eqnarray}}

\usepackage{amsmath,amssymb}
\usepackage{fixmath}
\usepackage[normalem]{ulem}

\usepackage{comment}
\usepackage{booktabs}

\newcommand{\ii}{\mathrm{i}}

\begin{document}

\title{Diagrammatic quasi-Monte Carlo study of a
one-dimensional strongly interacting Fermi gas at finite temperatures}

\author{Hiroyuki Tajima}
\affiliation{Department of Physics, Graduate School of Science, The University of Tokyo, Tokyo 113-0033, Japan}
\affiliation{RIKEN Nishina Center, Wako 351-0198, Japan}
\affiliation{Quark Nuclear Science Institute, The University of Tokyo, Tokyo 113-0033, Japan}

\date{\today}

\begin{abstract}
We theoretically study the
finite-temperature equation of state of a one-dimensional attractive Fermi
gas using a randomized diagrammatic quasi-Monte Carlo method.
We evaluate self-energy corrections through fourth order in the non-bold particle-particle
ladder diagrams around a Hartree mean field and compare the resulting densities with
lattice quantum Monte Carlo calculations and a self-consistent $T$-matrix approximation.
For weak attractive interactions, the higher-order corrections give a
numerically stable evaluation of the density equation of state, showing good agreement with the lattice quantum Monte Carlo result.
On the other hand, for stronger attractive interactions,
the order dependence becomes pronounced even where the non-bold particle-particle ladder resummation remains finite in the infrared limit.
Moreover, it is found that the applicable range of the non-bold particle-particle scheme is larger than that of the bold one.
Also, the lowest-order non-bold scheme, corresponding to the non-self-consistent $T$-matrix approximation, shows better agreement with the lattice quantum Monte Carlo result.
Our work would be useful for developing more reliable and suitable diagrammatic schemes in strongly interacting fermionic systems.
\end{abstract}

\maketitle

\section{Introduction}

Understanding how interactions give rise to the collective properties of
quantum many-body systems is a fundamental problem across condensed-matter, atomic, and
nuclear physics~\cite{fetter2012quantum}. 
Even for simple microscopic Hamiltonians, strong correlations can make the many-body problem difficult to solve, where a small
perturbative parameter may be absent, while the number of contributing
processes increases rapidly with expansion order.
In this sense, approximate treatments
are indispensable, together with quantitative tests of their accuracy and range of applicability.

Diagrammatic methods describe these correlations in terms of propagators
and interaction vertices~\cite{van2010diagrammatic}.
Resumming a certain class of diagrams can
incorporate processes that are inaccessible at any low order in the bare
interaction.
For attractive fermions, the particle-particle ladder diagrams involve
repeated scattering and form the basis of
the $T$-matrix approximation~\cite{galitskii1958energy,PhysRev.124.287}.
Its predictive power depends on the choice of
propagators and on the correlations omitted from the resummation.
In particular, dressing the propagators self-consistently and adding
higher-order self-energy diagrams are distinct ways of extending a ladder
approximation.
While the particle-particle ladder scheme with the bare propagator $G_0$, called non-self-consistent $T$-matrix approximation ( $G_0G_0$),
has been widely used for describing pairing fluctuations and pseudogap effects~\cite{PhysRevLett.83.1926,PhysRevB.66.024510,PhysRevA.80.033613} in the crossover regime between the Bardeen-Cooper-Schrieffer (BCS) superfluid and the molecular Bose-Einstein condensate (BEC)~\cite{strinati2018bcs,ohashi2020bcs},
the particle-particle ladder scheme with the dressed propagator $G$ (self-consistent $T$-matrix approximation, $GG$)~\cite{haussmann1993crossover,PhysRevB.49.12975,PhysRevA.75.023610} shows good agreement with experimental results~\cite{horikoshi2010measurement,navon2010equation,nascimbene2010exploring,ku2012revealing,PhysRevX.7.041004,hoinka2017goldstone,PhysRevLett.128.100401} and lattice quantum Monte Carlo simulations~\cite{PhysRevA.78.023625,PhysRevLett.103.210403,PhysRevLett.106.205302,PhysRevLett.110.090401,PhysRevLett.124.090604,PhysRevLett.125.043402,PhysRevLett.125.060403} of three-dimensional Fermi gases.
Accordingly, the $GG$ scheme has been extended to Fermi-gas systems with a population imbalance~\cite{frank2018universal,PhysRevA.99.063606,PhysRevResearch.3.043068,PhysRevB.107.054505}, a mass imbalance~\cite{PhysRevA.90.043622}, two dimensions~\cite{PhysRevLett.112.135302,matsumoto2018pseudogap}, and mixed dimensions~\cite{2yrl-2h7h}.
Moreover, partially dressed schemes such as $GG_0$ approach~\cite{PhysRev.124.670,PhysRevB.56.R11407,PhysRevLett.81.4708} and dressing loop in the self-energy (extended $T$-matrix approximation, ETMA)~\cite{PhysRevA.86.043622,PhysRevA.88.053621,PhysRevA.89.013618,PhysRevA.89.033617,PhysRevA.93.013610,PhysRevA.95.043625} have been developed, and these variations have been examined systematically~\cite{PhysRevB.99.094502}.
Other partially self-consistent frameworks have also been developed for studying polarized Fermi gases~\cite{PhysRevA.90.053629,4wwz-xg5q}.

To achieve more accurate results,
it is important to include all the possible diagrams without selecting a certain class of diagrams.
A diagrammatic Monte Carlo (DMC) method enables us to evaluate diagrammatic contributions to physical quantities systematically~\cite{van2010diagrammatic}.
So far, the DMC method has been applied to the analyses of the superfluid critical temperature~\cite{PhysRevLett.101.090402} and the unitary-gas equation of state~\cite{van2012feynman,PhysRevLett.121.130405,PhysRevLett.121.130406} in strongly interacting Fermi gases.
Although the convergence of the diagrammatic expansion should be carefully addressed, the DMC method is basically free from the finite-size effect and the sign problem originating from the fermionic determinant, in contrast to the lattice quantum Monte Carlo (LQMC) technique~\cite{PhysRevLett.99.250201}.
Recently, the DMC calculation has been combined with the quasi-Monte Carlo method~\cite{PhysRevLett.125.047702} using the randomized
quasi-Monte Carlo integration based on scrambled Sobol point sets~\cite{Sobol1967,Owen1997},
leading to a faster convergence with respect to the sampling number.

While these diagrammatic approaches are numerically demanding owing to the multidimensional integrals involved, one-dimensional Fermi gases offer a useful setting for assessing their accuracy.
The Gaudin--Yang model describes two-component fermions interacting through
a contact potential~\cite{Gaudin1967,Yang1967}.  Thermodynamic quantities of this system have been studied using the LQMC method~\cite{Hoffman2015,PhysRevA.109.033305}, the thermodynamic Bethe ansatz~\cite{He2016},
and 
the complex Langevin method~\cite{PhysRevA.92.063609,PhysRevD.95.094502,PhysRevResearch.3.033180}
at finite temperatures.
Previous applications
of the non-self-consistent $T$-matrix approximation have also examined
pairing fluctuations and pseudogap phenomena in this system~\cite{Tajima2020}. 
These complementary
approaches allow the consequences of different diagrammatic treatments to
be compared in the same physical model.
In particular, the number-density equation of state obtained by the non-self-consistent $T$-matrix approximation shows unexpectedly good agreement with the LQMC results~\cite{Hoffman2015} up to intermediate couplings~\cite{Tajima2020}.
It is pertinent to assess whether this agreement remains robust under higher-order corrections.
Moreover, thermal properties of this one-dimensional system are accessible in cold atom experiments~\cite{PhysRevLett.94.210401,PhysRevLett.127.113602}.

In this paper, we investigate many-body corrections beyond the non-self-consistent $T$-matrix approximation in a one-dimensional two-component Fermi gas with an attractive interaction.
Each diagrammatic contribution is evaluated using the Green's function with the Hartree self-energy~\cite{Tajima2020}.
The multidimensional diagram integrals are evaluated by randomized
quasi-Monte Carlo integration based on scrambled Sobol point sets~\cite{Sobol1967,Owen1997}.
Thus, we refer to this approach as a diagrammatic quasi-Monte Carlo method (DqMC).
We examine how the density equation of state changes with the diagrammatic order and compare it with the lattice Monte Carlo simulation and the self-consistent $T$-matrix approximation (i.e., $GG$ approach).
We also discuss the applicable interaction range of the non-bold $G_0G_0$ scheme based on the infrared singularity of the ladder resummation that implies an artificial phase transition in one dimension, and compare it with the $GG$ case.

This paper is organized as follows.
In Sec.~\ref{sec:2}, we introduce the Gaudin-Yang model.
In Sec.~\ref{sec:3}, we present the diagrammatic formalism.
Throughout the paper, we set $\hbar=k_{\rm B}=1$, and take the system length to be unity.

\section{Gaudin-Yang model}
\label{sec:2}
We consider a homogeneous one-dimensional two-component Fermi gas (i.e., Gaudin-Yang model) with
Hamiltonian
\begin{align}
 \hat H={}&\sum_{\sigma=\uparrow,\downarrow}
 \int dx\,\hat\psi_\sigma^\dagger(x)
 \left(-\frac{\partial_x^2}{2m}-\mu_\sigma\right)
 \hat\psi_\sigma(x) \nonumber \\
 &+g\int dx\,\hat n_\uparrow(x)\hat n_\downarrow(x),
 \label{eq:hamiltonian}
\end{align}
where
$\hat{\psi}_\sigma^{\dagger}(x)$ is a field operator of a fermion with a spin $\sigma=\uparrow,\downarrow$ and a mass $m$.
The second term of Eq.~\eqref{eq:hamiltonian} describes the contact-type attractive interaction with a coupling strength $g<0$,
where $\hat{n}_{\sigma}(x)=\hat{\psi}_{\sigma}^{\dagger}(x)\hat{\psi}_{\sigma}(x)$ is an operator of the number density being conjugate to the chemical potential $\mu_\sigma$.
In this paper, we consider a spin-balanced system with the spin-independent chemical potential $\mu_\uparrow=\mu_\downarrow\equiv \mu$.

To characterize thermodynamic quantities, we introduce dimensionless parameters
\begin{align}
 x&=\beta\mu,
 &\lambda^2&=\beta m g^2,
 \label{eq:dimensionless}
\end{align}
where $\beta=1/T$ is the inverse temperature and $\lambda$ measures the
attractive coupling.
In terms of the scattering length $a_{\rm 1D}$,
we have $g=-2/(ma_{\rm 1D})$.
In this regard, $\lambda$ can also be represented as the ratio between $T$ and the two-body binding energy $E_{\rm B}=1/(ma_{\rm 1D}^2)$ as $\lambda^2=4E_{\rm B}/T$.

\section{Formalism}
\label{sec:3}
In this section, we show the formalism of diagrammatic expansions, starting from the Hartree self-consistent mean-field approximation to the DqMC method.

\subsection{Hartree mean-field approximation}
In contrast to the higher-dimensional cases,
the contact-type coupling does not involve an ultraviolet divergence and thus the Hartree mean field is important~\cite{Tajima2020}.
We first introduce the self-consistent mean-field approximation in the density channel and incorporate higher-order diagrammatic contributions on this basis.
The building block of Feynman diagrams is given by the Hartree Green's function
\begin{align}
 G_{{\rm H},\sigma}(k,\ii\omega_\ell)&=
 \frac{1}{\ii\omega_\ell-\frac{k^2}{2m}+\mu-\Sigma_{{\rm H},\sigma}},
 \label{eq:GH}
\end{align} 
where
$k$ is a single-particle momentum,
$\omega_n=(2\ell+1)\pi T$ is a fermionic Matsubara frequency ($\ell\in\mathbb{Z}$),
\begin{align}
 \Sigma_{{\rm H},\sigma}&=g n_{{\rm H},\bar{\sigma}}
 \label{eq:hartree}
\end{align}
is the Hartree self-energy ($\bar{\sigma}$ is the opposite component of $\sigma$), and
\begin{align}
 n_{{\rm H},\sigma}
 &=\frac{1}{\beta}\sum_{k,\ell} G_{{\rm H},\sigma}(k,\ii\omega_\ell)\nonumber \\&=
 \sum_{k}
 f\!\left(\frac{k^2}{2m}-\mu_\sigma+\Sigma_{{\rm H},\sigma}\right)
 \label{eq:nH}
\end{align}
is the number density within the Hartree self-consistent mean-field approximation.
In Eq.~\eqref{eq:nH}, $f(\xi)=[\exp(\beta\xi)+1]^{-1}$ is the Fermi distribution function.

\subsection{$T$-matrix approximation}
On the basis of the Hartree mean field,
we incorporate pairing fluctuations induced by the attractive interaction.
To this end,
we introduce an in-medium $T$ matrix
\begin{align}
 \Gamma_{\rm H}(q,\ii\Omega_\ell)
 &=\frac{g}{1-g\Pi_{\rm H}(q,\ii\Omega_\ell)}-g,
 \label{eq:gammaH}
 \end{align}
where
$q$ is two-particle momentum,
$\Omega_{\ell}=2\ell\pi T$ is a bosonic Matsubara frequency, and 
\begin{align}
    \Pi_{\rm H}(q,\ii\Omega_\ell)
    &=-\frac{1}{\beta}\sum_{k,\ell'}G_{{\rm H},\uparrow}(k+q,\ii\omega_{\ell'}+\ii\Omega_{\ell}) \nonumber \\
    &\quad\quad\quad\times
    G_{{\rm H},\downarrow}(-k,-\ii\omega_{\ell'})
\end{align}
is the particle-particle correlation function.
In Eq.~\eqref{eq:gammaH}, the lowest-order term is subtracted because the associated self-energy is already included in $\Sigma_{\rm H}$.

The non-self-consistent $T$-matrix approximation gives the lowest-order self-energy in the non-bold $G_0G_0$ scheme of DqMC.
Its explicit form reads
\begin{align}
\label{eq:sigma_tma}
    \Sigma_{\sigma}^{\rm TMA}(k,\ii\omega_\ell)
    &=\frac{1}{\beta}\sum_{q,\ell'}\Gamma_{\rm H}(q,\ii\Omega_{\ell'})
    G_{{\rm H},\bar{\sigma}}(q-k,\ii\Omega_{\ell'}-\ii\omega_\ell).
\end{align}
In this paper, we also compare our results with the self-consistent $T$-matrix approximation, where the self-energy is given by
\begin{align}
    \Sigma_{\sigma}^{\rm SCTMA}(k,\ii\omega_\ell)
    &=\frac{1}{\beta}\sum_{q,\ell'}\Gamma_{\rm S}(q,\ii\Omega_{\ell'})
    G_{{\rm S},\bar{\sigma}}(q-k,\ii\Omega_{\ell'}-\ii\omega_\ell).
    \label{eq:sigma_sctma}
\end{align}
The dressed Green's function $G_{{\rm S},\sigma}(k,\ii\omega_\ell)$ in Eq.~\eqref{eq:sigma_sctma} is determined self-consistently from
\begin{align}
 G_{{\rm S},\sigma}(k,\ii\omega_\ell)
 &= \frac{1}{\ii\omega_\ell-\frac{k^2}{2m}+\mu_\sigma
    -\Sigma_{{\rm H},\sigma}^{\rm S}
    -\Sigma_{\sigma}^{\rm SCTMA}(k,\ii\omega_\ell)},
\end{align}
where 
 $\Sigma_{{\rm H},\sigma}^{\rm S}= gn_{{\rm S},\bar{\sigma}}$ and $n_{{\rm S},\bar{\sigma}}$ is the density obtained from $G_{{\rm S},\bar{\sigma}}$ as
 $n_{{\rm S},\bar{\sigma}}=\frac{1}{\beta}\sum_{k,\ell}G_{{\rm S},\bar{\sigma}}(k,\ii\omega_\ell)$.
Moreover, $\Gamma_{\rm S}(q,\ii\Omega_{\ell'})$ in Eq.~\eqref{eq:sigma_sctma} consists of $G_{\rm S}(k,\ii\omega_\ell)$ as
\begin{align}
 \Gamma_{\rm S}(q,\ii\Omega_\ell)
 &=\frac{g}{1-g\Pi_{\rm S}(q,\ii\Omega_\ell)}-g,
 \label{eq:gammaS}
 \end{align}
where
\begin{align}
    \Pi_{\rm S}(q,\ii\Omega_\ell)
    &=-\frac{1}{\beta}\sum_{k,\ell'}G_{{\rm S},\uparrow}(k+q,\ii\omega_{\ell'}+\ii\Omega_{\ell}) \nonumber \\
    &\quad\quad\quad\times
    G_{{\rm S},\downarrow}(-k,-\ii\omega_{\ell'})
    \label{eq:pp_sctma}
\end{align}
is the particle-particle correlation function with dressed Green's functions.
We briefly note that, although $\Pi_{\rm H}$ contains $G_{\rm H}$ with $G_{\rm H}$ instead of the bare Green's function $G_0$,
its basic structure is the same as in the $G_0G_0$ approach.
Also, $\Sigma^{\rm SCTMA}$ is also refer to as the $GG$ approach as $\Pi_{\rm S}$ involves fully dressed $G_{\rm S}$. 

\subsection{DqMC}
Hereafter, we consider higher-oder diagrams involving non-bold ladder diagrams represented by $\Gamma_{\rm H}$.
The higher-order self-energy is organized by the number $N$ of $\Gamma_{\rm H}$ as
\begin{align}
 \Sigma_{\sigma}(k,\ii\omega_\ell)
 &=\sum_{N=1}^{\infty}\Sigma_{\sigma}^{(N)}(k,\ii\omega_\ell).
 \label{eq:sigmaexpansion}
\end{align}

Let $\mathcal{T}_{N,\sigma}$ be the set of self-energy topologies
with $N$ ladder lines and external spin $\sigma$. Then, we obtain~\cite{PhysRevB.99.035140}
\begin{align}
 \Sigma_\sigma^{(N)}(k,\ii\omega_\ell)
 &= \sum_{\mathcal{D}\in\mathcal{T}_{N,\sigma}}
    \int_0^\beta d\tau\, e^{\ii\omega_\ell\tau}
    \mathcal{I}_{\mathcal{D},\sigma}(k,\tau),\\
 \mathcal{I}_{\mathcal{D},\sigma}(k,\tau)
 &= s_\Sigma(\mathcal{D})
    \int\prod_{a=1}^{N}\frac{dq_a}{2\pi}
    \int_{[0,\beta]^{2N-2}}\prod_{b=1}^{2N-2}d\tau_b
    \nonumber\\
 &\quad\times
    \prod_{v=1}^{N}\Gamma_{\rm H}(Q_v,\Delta \tau_v^\Gamma)
    \prod_{j=1}^{2N-1}G_{{\rm H},\sigma_j}(K_j,\Delta \tau_j^G),
    \label{eq:IDsigma}
\end{align}
where $q_a$ and $\tau_b$ are the independent loop momenta and
internal endpoint imaginary times, respectively. The external endpoint
times are fixed at $0$ and $\tau$. The momenta $Q_v$ and $K_j$
are assigned by momentum conservation, and $\Delta \tau_v^\Gamma$ and
$\Delta \tau_j^G$ are the oriented time differences for the ladder diagram ($\Gamma_{\rm H}$)
and fermion lines ($G_{{\rm H},\sigma_j}$), respectively. 
Let $\tau_v^{\rm C}$ and $\tau_v^{\rm A}$ denote the imaginary
times at the pair-creation and pair-annihilation endpoints of
ladder $v$, respectively. The creation endpoint attached to
the incoming external leg is set to $0$, and the annihilation
endpoint attached to the outgoing external leg is set to $\tau$.
The remaining endpoint times are the integration variables
$\tau_b$. The time arguments of ladder $v$ and of a fermion
line $j$ directed from the annihilation endpoint of ladder $v$
to the creation endpoint of ladder $w$ are, respectively,
\begin{align}
 \Delta\tau_v^\Gamma &= \tau_v^{\rm A}-\tau_v^{\rm C},\\
 \Delta\tau_j^G &= \tau_w^{\rm C}-\tau_v^{\rm A}.
\end{align}
The spin $\sigma_j$ is that of
the $j$th internal fermion line, and each ladder connects an
opposite-spin pair. 
We note that the amputated external legs do not enter
the product of fermion propagators.
The sign multiplying the product of propagators and ladders is
\begin{align}
 s_\Sigma(\mathcal{D}) &= (-1)^{N+L_{\mathcal{D}}},
\end{align}
where $L_{\mathcal{D}}$ counts closed fermion loops of either
spin, excluding the open external fermion path.

\begin{figure}[t]
 \centering
 \includegraphics[width=\columnwidth,height=0.50\textheight,keepaspectratio]{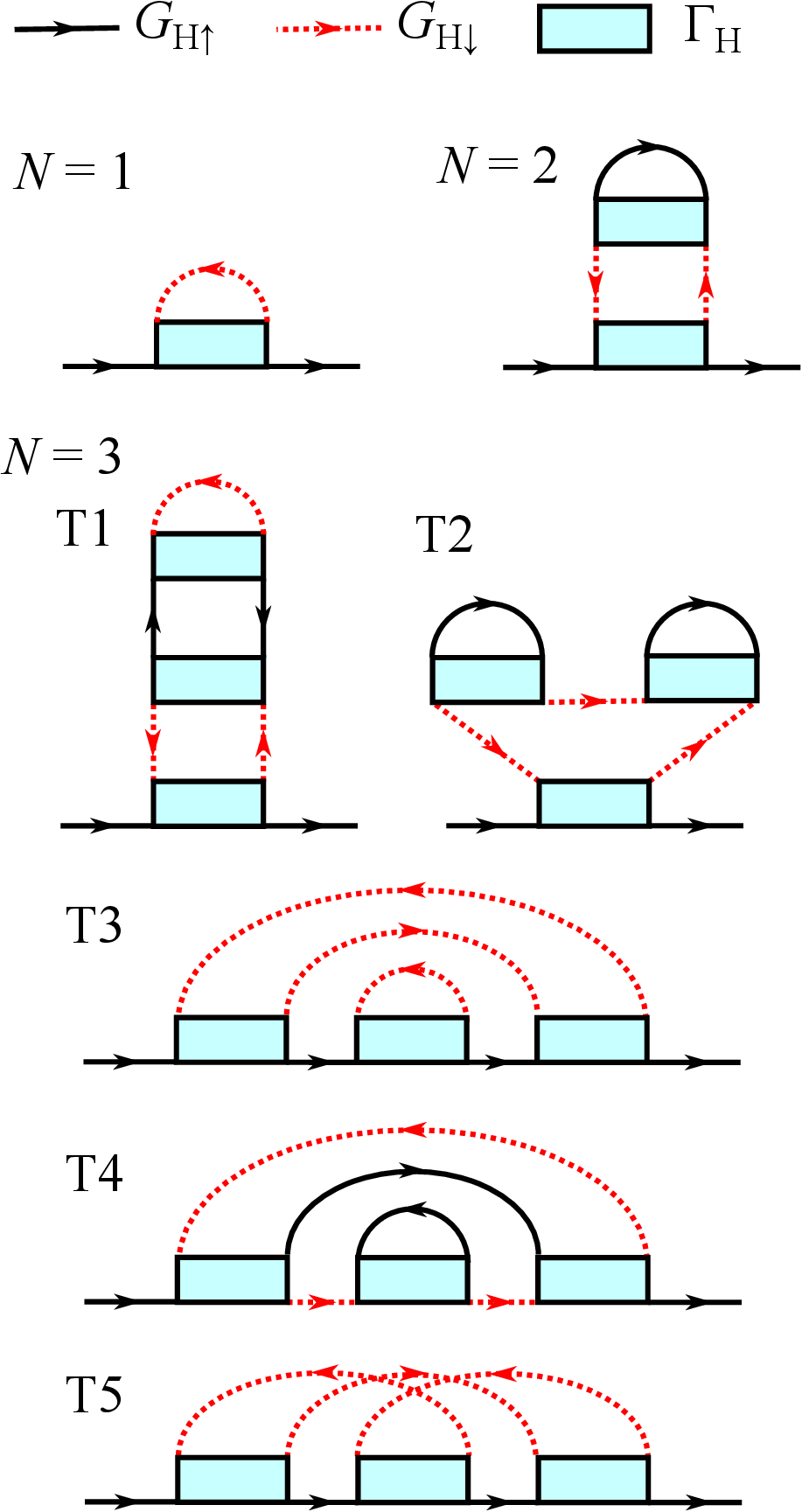}
 \caption{Lower-order self-energy topologies of $\Sigma_{\sigma=\uparrow}$.  Solid black lines denote
 $G_{{\rm H},\uparrow}$, dotted red lines denote
 $G_{{\rm H},\downarrow}$, and filled boxes
 denote $\Gamma_{\rm H}$.  
 The measuring up-spin propagator is opened into the
 external legs.}
 \label{fig:loworder}
\end{figure}

Figure~\ref{fig:loworder} shows the diagrammatic representations of $N=1,2,3$.
There is one connected one-particle-irreducible (1PI) self-energy topology at
each of the first two orders, and five at $N=3$, being consistent with Ref.~\cite{PhysRevB.99.035140}.
The labels $\mathcal{T}_n$ at $N=3$ distinguish individual topologies.
At $N=1$, the only internal fermion line has spin $\bar\sigma$
and forms a single closed loop. The diagrammatic sign is thus
$s_\Sigma=(-1)^{1+1}=+1$. The ladder and the internal fermion
line connect the same two endpoints with opposite orientations,
so the imaginary-time self-energy is
\begin{align}
 \Sigma_\sigma^{(1)}(k,\tau)
 &= \sum_q \Gamma_{\rm H}(q,\tau)
    G_{{\rm H},\bar\sigma}(q-k,-\tau).
\end{align}
Fourier transformation to fermionic Matsubara frequencies gives
\begin{align}
 \Sigma_\sigma^{(1)}(k,\ii\omega_\ell)
 &= \int_0^\beta d\tau\,e^{\ii\omega_\ell\tau}
    \sum_q \Gamma_{\rm H}(q,\tau)
    G_{{\rm H},\bar\sigma}(q-k,-\tau) \nonumber\\
 &= \frac{1}{\beta}\sum_{q,\ell'}
    \Gamma_{\rm H}(q,\ii\Omega_{\ell'})
    G_{{\rm H},\bar\sigma}
      (q-k,\ii\Omega_{\ell'}-\ii\omega_\ell) \nonumber\\
 &= \Sigma_\sigma^{\rm TMA}(k,\ii\omega_\ell).
\end{align}
In this way, one can find that $\Sigma_\sigma^{(1)}(k,\ii\omega_\ell)$ reproduces $\Sigma_\sigma^{{\rm TMA}}(k,\ii\omega_\ell)$ in Eq.~\eqref{eq:sigma_tma}.
Moreover, we note that the second-order diagram and the third-order diagrams $\mathcal T_1$ and
$\mathcal T_2$ in Fig.~\ref{fig:loworder} are contained in the ETMA~\cite{PhysRevA.86.043622,PhysRevA.88.053621,PhysRevA.89.013618,PhysRevA.89.033617,PhysRevA.93.013610,PhysRevA.95.043625}.
They are generated by expanding
the dressed propagator that closes the first-order self-energy
diagram. 
At $N=3$, $\mathcal T_1$ and $\mathcal T_2$ correspond to nested
and successive self-energy insertions, respectively. 
The remaining third-order diagrams, $\mathcal T_3$--$\mathcal T_5$, are absent from
the ETMA.

\begin{figure*}[t]
 \centering
 \includegraphics[width=\textwidth,height=0.65\textheight,keepaspectratio]{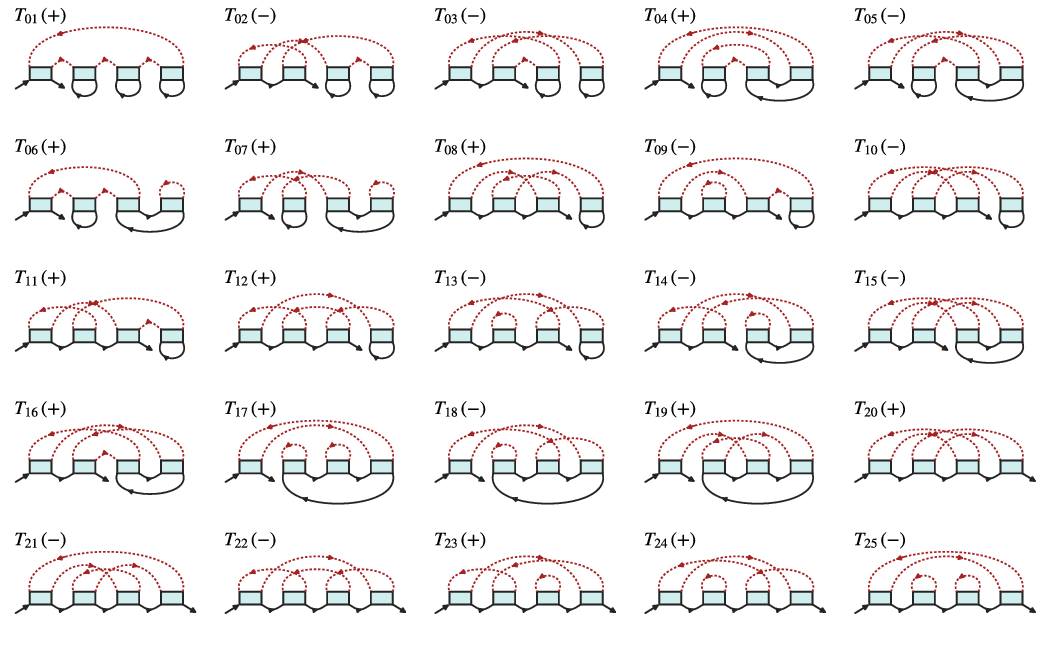}
 \caption{The 25 self-energy topologies at $N_{\rm max}=4$.
 The line notation is the same as in Fig.~\ref{fig:loworder}.
 Parentheses indicate the self-energy signs $s_{\Sigma}(\mathcal{D})$ associated with fermion loops $L_{\mathcal{D}}$.}
 \label{fig:n4}
\end{figure*}

To obtain the diagrammatic expression of $\Sigma_\sigma^{(N)}$,
we use diagram-generation rules analogous to those of DMC~\cite{PhysRevB.99.035140} to enumerate the distinct self-energy topologies through
the fourth order.
As shown in Fig.~\ref{fig:n4},
at $N=4$ we have 25 diagrams that are topologically distinguishable.
For each topology, we construct the integrand from its
connectivity and evaluate the momentum and imaginary-time integrals
by randomized quasi-Monte Carlo integration using scrambled Sobol
points, as we shall show below.

\subsection{Randomized Sobol integration}

We evaluate the contribution of each topology separately using
scrambled Sobol points~\cite{Sobol1967,Owen1997}. 
For a topology
$\mathcal{D}\in\mathcal{T}_{N,\sigma}$, the integration variables
are the $N$ independent loop momenta $q_a$, the $2N-2$ internal
endpoint times $\tau_b$, and the external relative time $\tau$
that enters the Fourier transform. Thus, we use Sobol points
$\bm z=(u_1,\ldots,u_N,v_1,\ldots,v_{2N-2},v_0)$ in
$[0,1]^{3N-1}$.

With each independent loop momentum restricted to
$[-q_{\max},q_{\max}]$
(where $q_{\rm max}$ is the cutoff momentum),
the linear mapping is
\begin{align}
 q_a &= q_{\max}(2u_a-1), &
 \tau_b &= \beta v_b, &
 \tau &= \beta v_0.
\end{align}
The corresponding integration measure is
\begin{align}
 d\tau\prod_{b=1}^{2N-2}d\tau_b
       \prod_{a=1}^{N}\frac{dq_a}{2\pi}
 &= J_0\,
 \prod_{a=1}^{N}du_a\,
          \prod_{b=0}^{2N-2}dv_b,
\end{align}
where
\begin{align}
 J_0 &= \beta^{2N-1}
        \left(\frac{2q_{\max}}{2\pi}\right)^N.
\end{align}
Once the endpoint times have been assigned, the line-time
arguments $\Delta\tau_v^\Gamma$ and $\Delta\tau_j^G$ are
computed from the connectivity of the diagram.

The ladder diagram has an integrable short-time singularity~\cite{PhysRevB.77.125101}, that is,
$\Gamma_{\rm H}(Q,\Delta\tau)\propto(\Delta\tau)^{-1/2}$
as $\Delta\tau\to0^+$.
With a linear time mapping, a small number of points near
zero can therefore carry large integration weights.
To avoid this singularity, we use the quadratic mapping
$\Delta\tau=\beta s^2$ in each ladder diagram, where $s$ is a Sobol coordinate
in $[0,1)$. Then, the Jacobian $2\beta s$ cancels the leading
$(\Delta\tau)^{-1/2}$ singularity.
For example, when the creation time $\tau_v^{\rm C}$ is
already assigned, the annihilation time is reconstructed as
\begin{align}
 \tau_v^{\rm A}
 &= (\tau_v^{\rm C}+\beta s^2)\bmod\beta.
\end{align}
where the modulo operation wraps the endpoint time into $[0,\beta)$, and we used the fact that $\Gamma_{\rm H}$ is periodic in imaginary time with period $\beta$.

Let $F_{\mathcal D,\sigma}(\bm z;k,\ii\omega_\ell)$ be the
product of $\Gamma_{\rm H}$ and $G_{{\rm H},\sigma}$ for diagram
$\mathcal D$, evaluated at the configuration specified by
$\bm z$ and multiplied by $s_\Sigma(\mathcal D)$ and the
Fourier factor $e^{\ii\omega_\ell\tau}$. Using a scrambled Sobol
point set $\{\bm z_i\}_{i=1}^{M}$ with $M=2^l$ points, where
$l$ is an integer, we estimate the self-energy as
\begin{align}
 {\Sigma}_\sigma^{(N)}(k,\ii\omega_\ell)
 &= \sum_{\mathcal D\in\mathcal T_{N,\sigma}}
    \frac{1}{M}\sum_{i=1}^{M}
    J_{\mathcal D}(\bm z_i)\,
    F_{\mathcal D,\sigma}(\bm z_i;k,\ii\omega_\ell),
\end{align}
where $J_{\mathcal D}$ is the full Jacobian of the mapping for
diagram $\mathcal D$.

\subsection{Number-density equation of state}
In practical calculations, we truncate the summation of the diagram at an order $N_{\rm max}$ as
\begin{align}
\bar \Sigma_\sigma(k,\ii\omega_\ell)&=\sum_{N=1}^{N_{\rm max}}\Sigma^{(N)}(k,\ii\omega_\ell).
 \label{eq:sigmak}
 \end{align}
 Then, the fully dressed Green's function reads
 \begin{align}
 G_{\sigma}(k,\ii\omega_\ell)
 &=\frac{1}{G_{{\rm H},\sigma}^{-1}(k,\ii\omega_\ell)-\bar\Sigma_{\sigma}(k,\ii\omega_\ell)}.
 \label{eq:dyson}
\end{align}
The number density $n$ is obtained as
\begin{align}
 n&=n_{\rm H}
 +\frac{1}{\beta}\sum_{\sigma,k,\ell}
 \left[G_{\sigma}(k,\ii\omega_\ell)-G_{{\rm H},\sigma}(k,\ii\omega_\ell)\right],
 \label{eq:density}
\end{align}
where $G_{{\rm H},\sigma}(k,\ii\omega_\ell)$ is subtracted to accelerate convergence of the Matsubara-frequency summation.
Moreover, we use $\sum_k\equiv \int\frac{dk}{2\pi}$ in the thermodynamic limit and
the parity and the conjugation symmetry reduce the numerical integration
to positive
$k$ and positive fermionic frequencies.
Unless stated otherwise, the full
grid uses $k/k_T\in[0,4.5\sqrt{2}]$ with 17 points and 48 positive Matsubara frequencies,
where $k_T=\sqrt{2mT}$ is the thermal momentum scale.
For the numerical benchmark, we use 64 independent scrambles,
with $M=2^{14}$ per first-order diagram, $M=2^{15}$ per second- and
third-order diagram, and $M=2^{16}$ per fourth-order diagram.
For the self-energy calculations,
we use a loop-momentum cutoff $q_{\max}/k_T=5\sqrt{2}$.

To estimate the statistical uncertainty of the DqMC calculation, we repeat the calculation with $R$ independent
realizations of the Sobol scrambling.
For each realization $r$, we evaluate the self-energy through the specified diagram order and calculate the density ratio $y_r=n_r/n_0$.
We obtain the mean $\bar y$ and its standard error $\Delta\bar y$,
\begin{align}
 \bar y &= \frac{1}{R}\sum_{r=1}^{R} y_r,
\end{align}
\begin{align}
\label{eq:errorbar}
 \Delta\bar y &=
 \sqrt{\frac{1}{R(R-1)}\sum_{r=1}^{R}(y_r-\bar y)^2}.
\end{align}
The resulting error bars $\Delta\bar y$ quantify the statistical uncertainty from
the randomized integration.

\section{Numerical Results}

\begin{figure*}[t]
 \centering
\includegraphics[width=\textwidth,height=0.64\textheight,keepaspectratio]{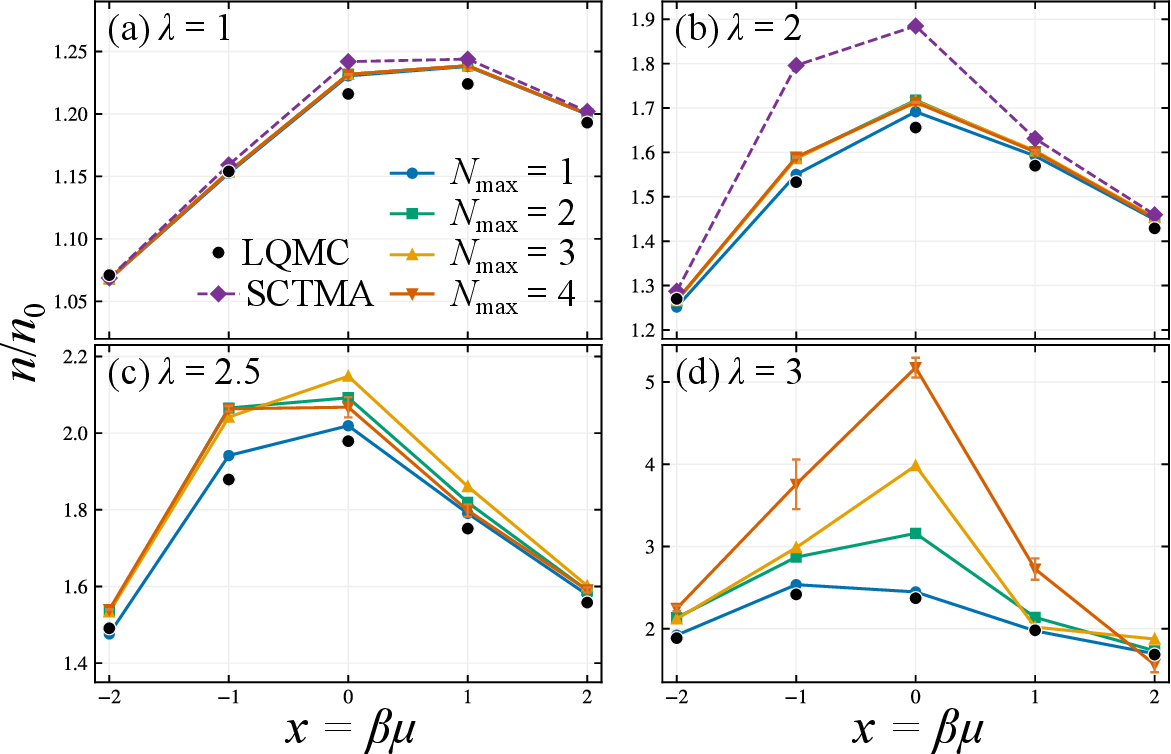}
 \caption{Number-density equation of state within the DqMC method through $N_{\rm max}=4$.
 The diamonds represent the result of the
 self-consistent $T$-matrix approximation (bold $N_{\rm max}=1$).
 The black dots show the LQMC results in Ref.~\cite{Hoffman2015}.
 Error bars on the non-bold results at $N_{\max}=4$ indicate one standard error of the mean over independent Sobol scramblings, defined by Eq.~\eqref{eq:errorbar}.
 }
 \label{fig:eos}
\end{figure*}

Figure~\ref{fig:eos} shows
the numerical result of the number-density equation of state $n/n_0$ as a function of $x=\beta\mu$ at different $\lambda=2\sqrt{E_{\rm B}/T}$ in a strongly interacting spin-balanced Fermi gas,
where
\begin{align}
    n_0=2\sum_{k}f\left(\frac{k^2}{2m}-\mu\right)
\end{align}
is a number density in a non-interacting Fermi gas.
Our results of the non-bold DqMC method are shown up to $N_{\rm max}=4$.
For comparison, we also plot the LQMC results~\cite{Hoffman2015} in Fig.~\ref{fig:eos}~\footnote{
A comparison with the LQMC data was reported in Ref.~\cite{He2016}.
In Fig.~\ref{fig:eos}, we use the LQMC
data of Ref.~\cite{Hoffman2015} as the benchmark, adopting the same
convention for the dimensionless coupling.}.
At $\lambda=1$ and $\lambda=2$, we show the results of the self-consistent $T$-matrix approximation using Eqs.~\eqref{eq:sigma_sctma}--\eqref{eq:pp_sctma},
which formally corresponds to the bold DqMC method with $N_{\rm max}=1$.
At negative chemical potentials ($x<0$), corresponding to the low-density regime,
the system is described by the fugacity expansion~\cite{Hoffman2015} and undergoes a classical mixture of dimers and thermally dissociated fermions.
In particular, at weak coupling, the interaction effect is negligible due to large thermal fluctuations, and thus $n/n_0$ approaches $1$ in the limit of $x\rightarrow-\infty$.
On the other hand, at positive chemical potential ($\mu>0$),
the system involves the Fermi-Dirac statistics beyond the fugacity expansion.
The limit of $x\rightarrow\infty$ can be regarded as the low-temperature or high-density limit,
depending on the ratio $\mu/E_{\rm B}$.
For fixed $\lambda$, $x\rightarrow\infty$ corresponds to $\mu/E_{\rm B}\rightarrow\infty$,
leading to the negligible interaction effect as $n/n_0\rightarrow 1$.
Eventually, the interaction effect becomes remarkable around $x=0$ for a given $\lambda$, as shown in Fig.~\ref{fig:eos}.

At $\lambda=1$, the DqMC result shows sufficient convergence with respect to $N_{\rm max}$.
Although our results slightly deviate from the LQMC result, the difference is less than $5\,\%$.
As reported in Ref.~\cite{Tajima2020}, the result for $N_{\rm max}=1$, corresponding to the non-self-consistent $T$-matrix approximation, shows good agreement with the LQMC result even for stronger couplings (i.e., $\lambda=2, 2.5$, and $3$).
At $\lambda=2$, the higher-order values ($N_{\rm max}=2,3$, and $4$) remain close on the scale of the total interaction correction.  
On the other hand, the self-consistent $GG$ $T$-matrix result overshoots the number density compared to the LQMC and DqMC results.
At $\lambda=2.5$ the behavior depends strongly on $x$.  
Around $x=0$ and $1$, the third- and fourth-order shifts are comparable to the
lower-order correction and alternate strongly.  
Finally, the DqMC result at $\lambda=3$
shows a pronounced dependence on the truncation order through fourth order.
While the result of $N_{\rm max}=1$ remains close to the LQMC data, larger $N_{\rm max}$ results substantially overestimate $n/n_0$ especially around $x=0$.

To understand the $N_{\rm max}$ dependence of the DqMC result,
it is important to examine the infrared behavior of $\Gamma_{\rm H}(q,i\Omega_\ell)$.
In three dimensions, it is known that this kind of ladder resummation involves the infrared divergence, indicating the superfluid/superconducting phase transition~\cite{thouless1960perturbation}.
Since such a phase transition is prohibited in one dimension, 
the occurrence of the infrared divergence in the ladder diagram can be regarded as the boundary of the applicable regime of the theoretical framework. 
Moreover, if one expands the self-energy with respect to the ladder diagrams with the infrared enhancement,
its convergence becomes worse.
In the present case,
the corresponding criterion reads $\Gamma_{\rm H}(q=0,\ii\Omega_\ell=0)\rightarrow \infty$, that is,
\begin{align}
 1-g\Pi_{\rm H}(q=0,\ii\Omega_\ell=0)=0.
 \label{eq:thouless}
\end{align}

\begin{figure}[t]
 \centering
 \includegraphics[width=\columnwidth]{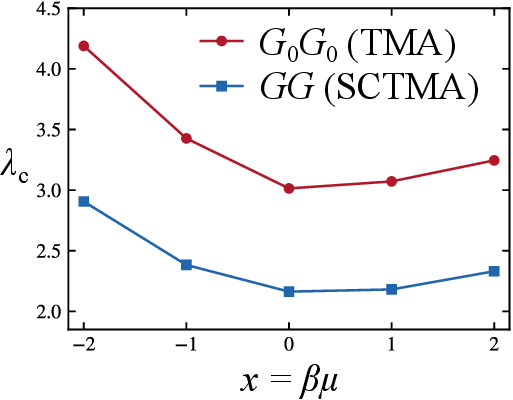}
 \caption{Boundary coupling strength $\lambda_{\rm c}$ of the non-bold $G_0G_0$ (TMA-type) and the bold $GG$ (SCTMA-type) schemes.
 While
 the red circles mark the couplings at which $1-g\Pi_{\rm H}(0,0)=0$ in the non-bold $G_0G_0$ scheme,
 the blue symbols indicate the last values of $\lambda$ at which the
self-consistent $GG$ calculation converged when continued from weaker
coupling at fixed $\beta\mu$.
 }
 \label{fig:boundaries}
\end{figure}

The resulting boundary coupling strength $\lambda_{\rm c}$ is shown in Fig.~\ref{fig:boundaries}. 
For comparison, we also show the last coupling at which the self-consistent
$GG$ iteration converged as $\lambda$ was increased at fixed
$\beta\mu$.
At stronger couplings, the iteration
became harder to converge, and in some runs the minimum of
$|1-g\Pi_{\rm S}(q,i\Omega_\ell)|$ on the numerical grid fell below
$10^{-3}$ during the iteration.
In both cases, 
the minima of $\lambda_{\rm c}$ lie near $x=0$, implying the strong correlations there.
In particular, in the non-bold $G_0G_0$ scheme,
we find the infrared divergence at $\lambda\simeq 3.014$ and $x=0$.
This result indicates that the non-convergent behavior of $n/n_0$ at $\lambda=3$ shown in Fig.~\ref{fig:eos} is deeply related to the infrared enhancement of $\Gamma_{\rm H}$.

In addition, one can find that the applicable region of the non-bold $G_0G_0$ scheme is wider than that of the bold $GG$ scheme.
This fact could be understood as the self-energy shift included in $\Pi_{\rm S}(q,\ii\Omega_\ell)$.
For simplicity, we may consider an approximate dressed propagator
\begin{align}
    G_{{\rm S},\sigma}(k,\ii\omega_\ell)\simeq\frac{1}{\ii\omega_\ell-\frac{k^2}{2m}+\mu-\Sigma_{{\rm H},\sigma}^{\rm S}-\tilde{\Sigma}_{\sigma}^{\rm SCTMA}},
\end{align}
where $\tilde{\Sigma}_{\sigma}^{\rm SCTMA}\simeq \Sigma_{\sigma}^{\rm SCTMA}(k_{\rm F},\ii\omega_\ell\rightarrow E_{\rm F})$ is the self-energy shift around the Fermi level $E_{\rm F}=k_{\rm F}^2/2m$. 
The self-energy shift in the pair propagator has been discussed extensively in population-imbalanced systems where the effective Fermi-surface mismatch is important to identify the phase transition~\cite{PhysRevA.86.043622,PhysRevA.88.053621,PhysRevA.89.013618,PhysRevA.89.033617,PhysRevA.93.013610,PhysRevA.95.043625,PhysRevA.90.053629,4wwz-xg5q}.
In the present case, the effective chemical potential $\mu^*=\mu-\Sigma_{{\rm H},\sigma}^{\rm S}-\tilde{\Sigma}_{\sigma}^{\rm SCTMA}$ plays a crucial role in determining the gapless pole of $\Gamma_{\rm S}$ 
in the Cooper channel.
Since $\mu^*$ is generally larger than $\mu-\Sigma_{{\rm H},\sigma}^{\rm S}$ in an attractively interacting system for a given $\mu$,
this argument suggests that the self-energy shift can enhance the infrared pair propagator and may contribute to the difficulty of converging the $GG$ iteration.

We note that the present study on the Gaudin-Yang model has similarities with the recent work on the Richardson model~\cite{PhysRevLett.134.182502} from the viewpoint of diagrammatic expansions applied to the simplified pairing model.
While the present case employs the expansion with respect to the resummed ladder diagram,
Ref.~\cite{PhysRevLett.134.182502} employs the expansion with respect to the bare coupling.
The ladder resummation is crucial for achieving a faster convergence in the low-density regime where the formation of the two-body bound state is dominant.
On the other hand, the bare-coupling expansion does not encounter the infrared divergence, and thus it can be applied to stronger coupling or lower temperature regimes.
At higher densities, the particle-hole channel should also be important~\cite{Tajima2020}. 
In this regard, the expansion basis can be improved by including the parquet-type diagrams~\cite{PhysRevE.80.046706}, which are out of scope in this work.

We also note that the present DqMC method is a fixed-order randomized quasi-Monte Carlo evaluation of an explicitly enumerated diagram set.
In this regard, it differs from a Markov-chain DMC simulation that samples topology space stochastically, although both approaches evaluate diagrammatic expansions.  
At $N\leq4$ explicit enumeration enables stringent
audits and efficient parallelization over topologies and independent
scrambles.

\section{Conclusion}
In this paper,
we have investigated thermodynamic properties of a finite-temperature Gaudin--Yang model using the diagrammatic expansion of the self-energy.
Our method is based on the Hartree mean field and its ladder resummation.
The self-energy is expanded with respect to the particle-particle ladder diagrams, and each contribution is evaluated by using the scrambled
Sobol integration.
The calculated number-density equation of state shows controlled order dependence for $\lambda=1$ and
$2$.
On the other hand, its convergence becomes worse in the strong-coupling low-temperature regime with $\lambda=2.5$ and $3$.
We have also shown that
the applicable interaction ranges of non-selfconsistent and self-consistent $T$-matrix approximations are different from each other.
Our result shows that the unexpected agreement between the lowest-order $T$-matrix approximation and the LQMC calculation in Ref.~\cite{Tajima2020} is not accidental, but higher-order corrections do not necessarily improve the numerical accuracy.
At the same time, our result indicates that it is important to improve the expansion basis to address stronger coupling or lower temperature regimes within the diagrammatic approach.

For future perspectives, it is interesting to apply the present framework to a $p$-wave unitary Fermi gas~\cite{PhysRevA.94.043636,PhysRevA.104.023319}.
It is also worth investigating the thermal equation of state in three-component fermions with three-body interaction~\cite{PhysRevLett.120.243002,PhysRevA.102.023313},
which indicates a similarity with the hadron-quark crossover in dense matter~\cite{PhysRevResearch.4.L012021,4ywp-752m}.

\begin{acknowledgments}
The author thanks J.~E.~Drut for providing the lattice Monte Carlo data in Ref.~\cite{Hoffman2015} used
in our earlier study~\cite{Tajima2020}.
The values reported there
also serve as a benchmark in the present work.
The author also thanks W.-B.~He and X.-W. Guan for sharing their thermodynamic Bethe ansatz results, and Haozhao Liang for helpful discussions.
The author used ChatGPT (OpenAI) to assist
with developing and debugging the numerical code, and revising parts of the manuscript. The author specified the calculation parameters and checks, reviewed
the suggested code changes, and verified the reported results
against the numerical outputs.
This work was supported by JSPS KAKENHI for Grants 
(Nos.~JP22K13981, JP23K22429, and JP26K07063).
\end{acknowledgments}

\section*{Data availability}
The numerical code and the data generated in this work for Figs.~\ref{fig:eos} and \ref{fig:boundaries} are available in Ref.~\cite{TajimaDqMCZenodo}.

\bibliography{references}

\end{document}